# Lattice Energy Reservoirs in Halide Perovskites: A Nonequilibrium Paradigm for Emerging Functionalities

Xiaoming Wen, Mehri Ghasemi, Xiaotao Hao, Baohua Jia

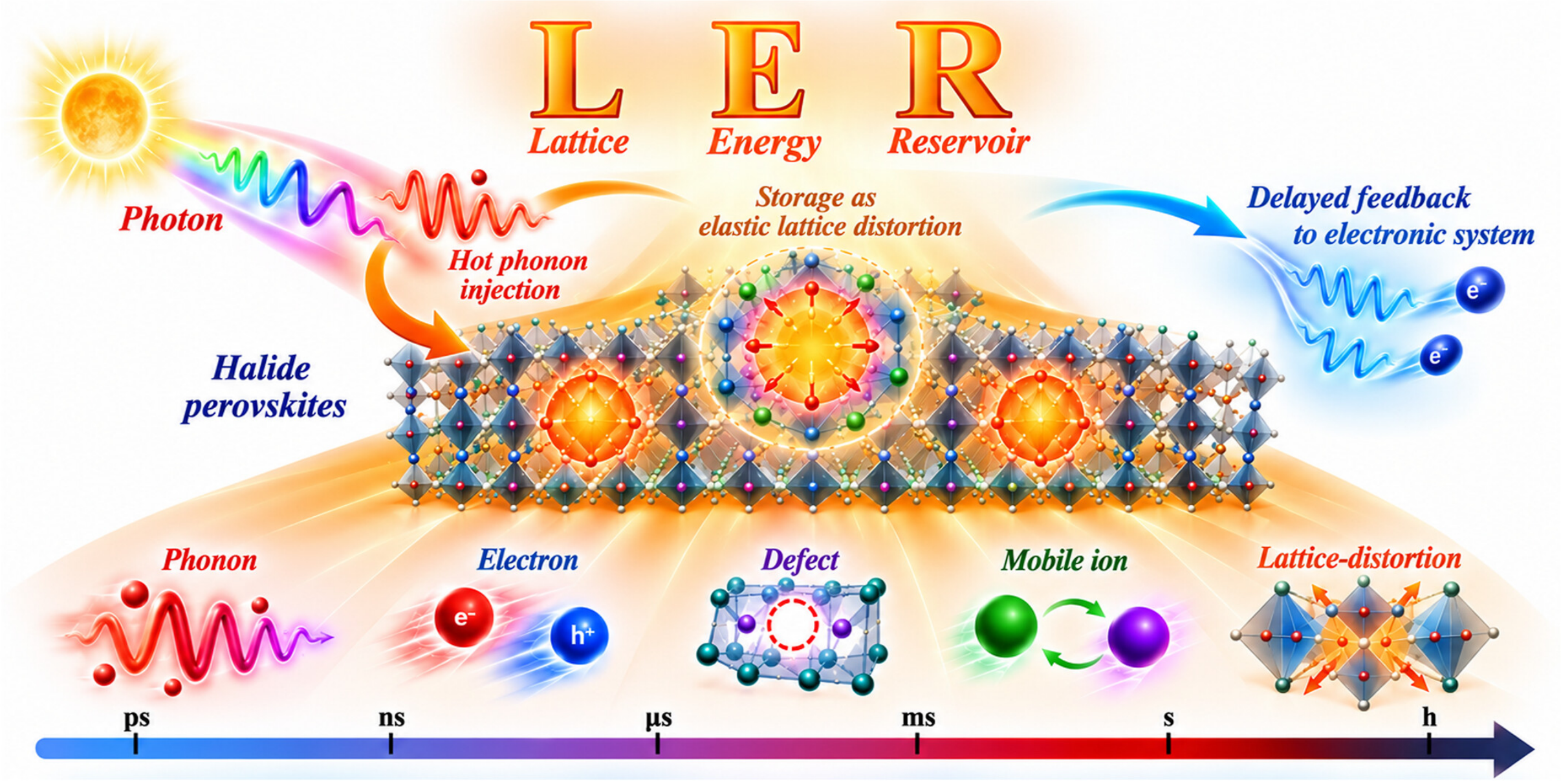

Lattice Energy Reservoirs (LERs) store phonon energy as localized elastic lattice distortions and release it through delayed feedback to electronic, ionic, and structural degrees of freedom. This coupling reshapes the coupled phonon, carrier, ionic, and lattice dynamics, thereby governing the evolving optoelectronic properties of halide perovskites.

# Perspective

# Lattice Energy Reservoirs in Halide Perovskites: A Nonequilibrium Paradigm for Emerging Functionalities

Xiaoming Wen*[1], Mehri Ghasemi[1], Xiaotao Hao[2] and Baohua Jia[1]

1: Centre for Atomaterials and Nanomanufacturing, RMIT University, Melbourne, 3000, Australia

2: School of Physics, State Key Laboratory of Crystal Materials, Shandong University, Shandong 250100, China

Email: xiaoming.wen@rmit.edu.au

## Abstract

Metal halide perovskites exhibit an extraordinary range of nonequilibrium phenomena that distinguish them from conventional semiconductors, including slowed hot-carrier cooling, efficient anti-Stokes photoluminescence, dynamic defect tolerance, variable long carrier lifetimes, light-soaking effects, persistent structural polarization, and long-lived memory responses. Although these phenomena are commonly interpreted through distinct physical mechanisms, their coexistence over timescales spanning more than twelve orders of magnitude suggests a broader nonequilibrium picture that remains to be fully established. In this Perspective, we discuss the emerging concept of lattice energy reservoirs (LERs) as a framework for understanding how energy can be transiently stored within the lattice and dynamically exchanged with electronic, phononic, ionic, and structural degrees of freedom. We examine how this nonequilibrium energy storage may provide a common physical basis for a wide range of unusual optoelectronic behaviors, while highlighting the experimental evidence, open questions, and opportunities for future investigation. Beyond offering new insights into the fundamental physics of halide perovskites, the LER framework suggests a new class of dynamic material functionalities, including adaptive optoelectronic responses, history-dependent carrier dynamics, and lattice-assisted energy management, providing new opportunities for designing next-generation optoelectronic materials and devices.

# 1. The Observational Crisis in Halide Perovskites

Metal halide perovskites have transformed optoelectronics because they combine strong light absorption, long carrier diffusion lengths, efficient radiative recombination and remarkable defect tolerance with low-temperature solution processability.[1-3] In a conventional semiconductor framework, these properties are usually interpreted through relatively fixed material parameters: band structure, defect density, carrier mobility, dielectric screening and recombination coefficients. Excitation creates carriers, carriers exchange energy with phonons, excess energy is efficiently dissipated into the lattice, and the system relaxes back toward equilibrium. Within this picture, the lattice acts primarily as a passive thermal bath.[4, 5]

Halide perovskites do not fit comfortably into this description. Over the past decade, a growing number of experiments have revealed dynamic responses. These observations span more than twelve orders of magnitude in time, from sub-picosecond carrier thermalization to hour-scale structural and memory effects,[6-9] and form a cross-timescale phenomenology that is difficult to reconcile with a stationary semiconductor picture (**Fig. 1**). Each phenomenon has often been treated as a separate anomaly, but together they point to a deeper problem: the physical state of a halide perovskite is not fixed during excitation, measurement or device operation. Instead, the material evolves under illumination, and this evolving state feeds back into carrier, phonon, defect, ionic and structural dynamics.

These observations are not limited to a single composition, sample geometry or measurement technique. They have been reported in three-dimensional, low-dimensional, single-crystal, polycrystalline and nanocrystalline halide perovskites, although their strength and timescale depend strongly on composition, excitation density, environment, defect landscape and device architecture.[4, 6, 7, 10-15] This diversity makes the phenomena difficult to dismiss as isolated artefacts or sample-specific instabilities. Instead, they suggest that halide perovskites possess an unusual capacity to retain, redistribute and express excitation history.

The central difficulty is that many of these behaviours imply non-stationarity. In a stationary semiconductor, repeated excitation probes the same material state, and quantities such as carrier lifetime, defect activity and optical response can be treated as reproducible material properties under fixed conditions. In halide perovskites, however, illumination can progressively alter photoluminescence (PL) intensity, recombination kinetics, conductivity, structural polarization and ion distribution. The measured response therefore depends not only on the instantaneous excitation, but also on the prior history of energy flow through the material.

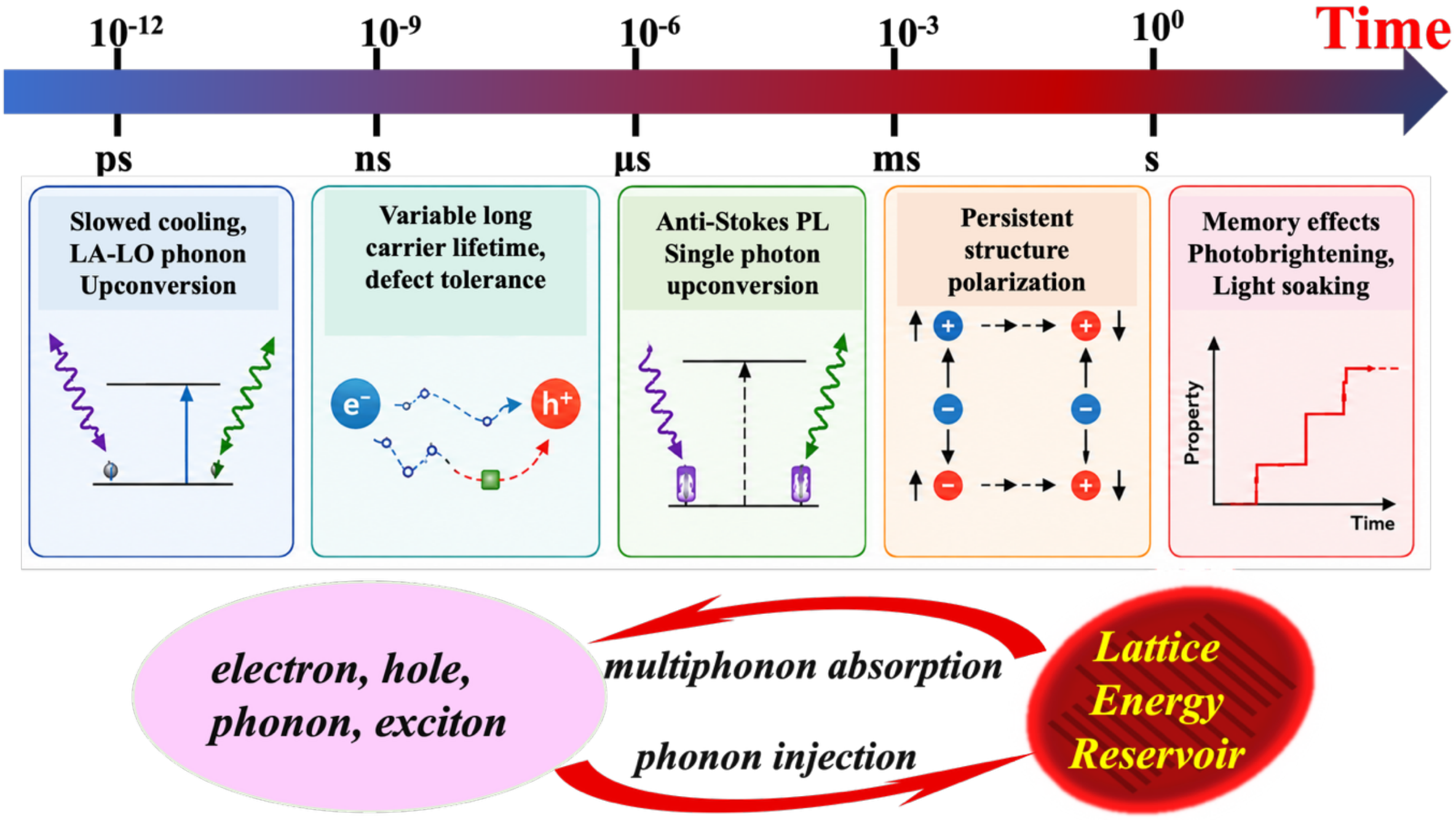

**Fig 1**. Nonequilibrium Phenomena in halide perovskites span more than 12 orders of magnitudes in time. [6, 7, 16-18]

This creates an observational crisis for conventional descriptions. Slowed hot-carrier cooling suggests that energy transferred to phonons is not always rapidly dissipated. Variable carrier lifetime and photobrightening suggest that recombination pathways evolve during measurement. Anti-Stokes PL implies that subgap carriers can access additional energy from the material. Persistent polarization and memory effects show that excitation can leave a long-lived structural or ionic imprint. Although these phenomena are often discussed separately, they share common signatures: delayed relaxation, history dependence, adaptive response and coupling between electronic, phononic, ionic and structural degrees of freedom.

The key question is therefore not whether halide perovskites display many anomalies; this is now well established. The deeper question is why such diverse nonequilibrium behaviours coexist in the same family of soft, strongly coupled semiconductors. Answering this question requires moving beyond a list of isolated observations toward a framework that can connect energy relaxation, carrier recombination, defect response, lattice dynamics, ion migration and memory across timescales.

Rather than providing a comprehensive review of all proposed mechanisms, this Perspective focuses on the emerging concept of lattice energy reservoirs (LERs). We discuss how LERs provide a new perspective for understanding the nonequilibrium physics of halide perovskites, summarize the current experimental evidence, and highlight the emerging material functionalities and future opportunities enabled by this framework.

## 2. The Limits of Phenomenon-Specific Interpretations

The unusual behaviour of halide perovskites has motivated a wide range of physical explanations. This diversity reflects genuine progress: many models have clarified important aspects of carrier relaxation, recombination, defect response, lattice dynamics and ion migration. However, most explanations were developed to address one phenomenon or one experimental window. As a result, the field now contains a set of partially successful, phenomenon-specific interpretations that are not easily combined into a single physical picture (Fig. 2).

Hot-carrier cooling provides a clear example.[6, 10, 19-22] Slowed cooling in halide perovskites is commonly discussed in terms of hot-phonon bottlenecks, acoustic-optical phonon upconversion, Auger heating, reduced phonon group velocity or inefficient heat dissipation. These mechanisms capture key features of ultrafast measurements, particularly the fluence dependence of cooling and the persistence of hot-carrier populations at high excitation density. Yet, by themselves, hot-phonon models mainly describe energy flow within the first few picoseconds to hundreds of picoseconds. They do not explain why the same materials also exhibit second-to-hour-scale light soaking, memory effects, persistent structural responses or history-dependent recombination.

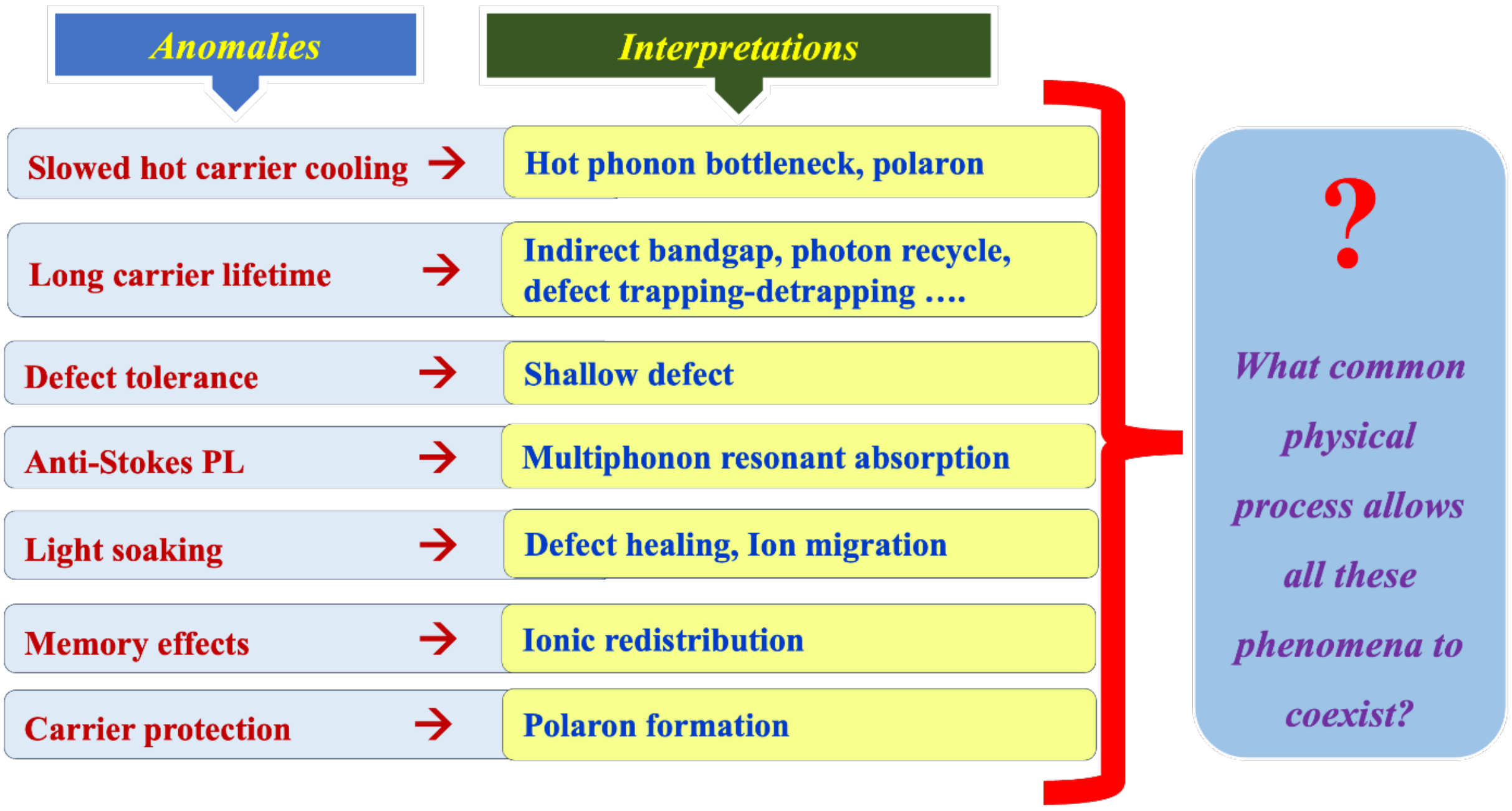

**Fig. 2**. Current interpretation is phenomenon-specific and fragmented.[9, 12, 15, 20, 21, 23-26] Each anomaly has been interpreted successfully within its own framework, but these frameworks largely disconnected and do not explain why all phenomena coexist in the same materials system.

Carrier lifetime has similarly been interpreted through multiple local mechanisms.[4, 7, 11, 16, 27-33] Long lifetimes and diffusion lengths have been attributed to shallow defects, trap-mediated recombination, indirect bandgaps, Rashba splitting, photon recycling, large polaron formation, dielectric screening and reduced electron-hole overlap. Each mechanism can improve agreement with certain measurements or materials. For example, shallow trapping-detrapping models can reproduce long PL tails, photon recycling can extend apparent emission lifetimes in optically thick samples, and polaronic screening can reduce non-radiative recombination. However, the same nominal material can exhibit lifetimes that vary by orders of magnitude depending on excitation history, repetition rate, detection dynamic range, wavelength and environmental conditions. A static lifetime model therefore risks converting a dynamic, history-dependent response into an apparently intrinsic material parameter.

Defect tolerance and photobrightening have also been described through several routes, including defect passivation, defect migration, light-induced chemical changes, oxygen-assisted surface processes, trap filling and reversible structural relaxation.[3, 17, 18, 34-37] These mechanisms are valuable because they emphasize that defect activity in halide perovskites is not fixed. Yet many of them remain local or sample-specific. Surface oxygen chemistry, for example, can explain some photobrightening observations in ambient environments, but cannot account for light-induced enhancement in encapsulated samples, single crystals, low-dimensional perovskites or vacuum conditions. Trap filling can explain an initial increase in emission, but it does not naturally explain long recovery times, memory, persistent polarization or delayed changes in carrier lifetime after repeated excitation.

Efficient anti-Stokes fluorescence provides another striking example.[23, 25, 38, 39] Halide perovskites can emit photons with energies higher than the excitation photon through single-photon upconversion processes. In ordinary semiconductors, large anti-Stokes shifts are expected to be inefficient because they require the absorption of multiple phonons or access to high-energy thermal populations. The observation of efficient anti-Stokes emission in perovskites therefore implies that subgap carriers can acquire additional energy from a non-equilibrium reservoir. This behaviour connects optical upconversion to the broader question of how excitation energy is stored, concentrated and returned to electronic states.

At still longer timescales, ion migration, phase segregation, hysteresis, memristive switching and persistent photoconductivity are often interpreted through mobile ions, vacancy redistribution, electrochemical reactions, ferroelectric-like domains or metastable structural states.[8, 17, 19, 40, 41] These mechanisms are essential for understanding device hysteresis and instability. However, ionic models often begin after the electronic excitation energy has already been dissipated. They rarely specify how ultrafast carrier and phonon dynamics create the energetic driving force for slow ionic or structural evolution, or why optical excitation can leave a memory that persists long after carrier recombination. Conversely, ultrafast hot-carrier models rarely connect to ion migration or memory. The two ends of the timescale spectrum are therefore often treated as separate problems.

Dynamic disorder and polaron models offer a broader bridge because they explicitly involve coupling between carriers and the soft lattice.[42-46] Large polarons, local strain fields, anharmonicity and fluctuating nanodomains are now recognized as central features of halide perovskites. These ideas help explain reduced carrier scattering, defect tolerance, lattice softness and unusual phonon behaviour. Nevertheless, dynamic disorder is often invoked as a descriptive background rather than a quantitative energy-storage mechanism. If the lattice is fluctuating, one must still ask whether those fluctuations merely scatter carriers, or whether they can store excitation energy, suppress dissipation and return energy to electronic or ionic degrees of freedom over long times.

The difficulty is therefore not that existing interpretations are incorrect. Most are physically meaningful within their own domains. The problem is that they are usually formulated as separate channels: hot phonons for cooling, traps for lifetime, polarons for screening, ions for hysteresis, defects for photobrightening, and structural disorder for slow relaxation. This separation is useful experimentally, but it obscures the possibility that these channels are coupled manifestations of a common nonequilibrium material state. Fig. 2 summarizes this fragmentation. Each phenomenon is connected to one or more established mechanisms, yet the mechanisms are typically arranged in parallel rather than integrated across timescales. A hot-phonon bottleneck explains why carrier cooling slows, but not why photoluminescence brightens minutes later. Ion migration explains hysteresis and memory, but not why efficient anti-Stokes emission can occur through single-photon excitation. Trap-mediated recombination explains decay tails, but not why the apparent lifetime depends on the previous illumination history. Polaron formation explains strong carrier-lattice coupling, but not by itself the persistence of energy over seconds or hours.

Existing mechanisms provide important insights into individual observations. Nevertheless, the coexistence of these diverse behaviors suggests that additional physical concepts may be required to understand the broader nonequilibrium characteristics of halide perovskites.

## 3. Lattice Energy Reservoirs: An Emerging Nonequilibrium Framework

Any physical framework capable of describing the diverse nonequilibrium behaviors of halide perovskites should account for persistent energy storage, dynamic carrier–lattice coupling, adaptive responses under illumination, and long-lived memory across multiple timescales. The emerging concept of lattice energy reservoirs provides one possible framework that naturally incorporates these characteristics.

The LERs are dynamically formed nanodomains localized in the soft lattice that can store phonon energy as elastic lattice deformation and feedback to the electron system.[47] **Fig.3 a-d** schematically show the dynamic LER formation. With continuous excitation, electron-phonon interaction leads to strong polaron formation in MHPs,[28, 48] where excess energy from hot carriers rapidly relaxes through the emission of hot phonons. The hot electrons then thermalize to the conduction band, primarily via symmetric Klemens decay and anti-symmetric Ridley decay.[49] Longitudinal-optical (LO) phonon can efficiently transfer into longitudinal-acoustic (LA) phonons and/or transverse-acoustic (TA) phonons and dissipate into the surrounding lattice. The soft lattice of MHPs enables efficient phonon-lattice coupling and forming transient local disorder lattice, developing as lattice distortion or deformation that can be store energy.[45, 46, 50, 51] As phonon energy is gradually injected, elastic lattice distortion can progressively develop within the LER, leading to increased potential energy. A strained LER boundary simultaneously forms, which suppresses acoustic phonon transport,[52-54] therefore, the energy dissipation is suppressed, the accumulation of high-density LA phonons in the LER yields a higher potential energy than the surrounding lattice. The hot LERs with sufficient elastic potential energy enable distinctive phonon upconversion and sub-bandgap carrier upconversion that are otherwise unfeasible under conventional conditions, **Fig. 3e-f.** The phonon upconversion process repopulates the phonon modes, thereby altering phonon dissipation and creating a phonon bottleneck, which manifests as slowed cooling of hot carriers. Sub-bandgap carrier upconversion interrupts conventional charge-carrier recombination and gives rise to non-Langevin recombination. This process directly leads to anti-Stokes fluorescence, prolonged and variable carrier lifetimes, dynamic defect tolerance, and photobrightening. The low energy dissipation can be attributed to suppression of acoustic phonons at strain boundaries, which act as phonon cavities,[55] suppressing thermal transport and thereby extending energy retention times up to seconds or hours, **Fig. 3g**. Under continuous illumination or higher-fluence excitation, more phonon energy is stored within hot LERs, leading to the increased potential energy in LERs and an increased density of hot LERs in the soft lattice.

The formation of LERs and the associated subgap carrier upconversion can be rationalized by the properties of MHPs: (1) The soft lattice enables elastic distortion under phonon injection; thus, phonon energy can be stored as elastic potential energy.[45, 50, 51] (2) strong electron-phonon coupling and polaron effects facilitate efficient phonon energy injection into lattice.[56, 57] (3) The strained LER boundary suppresses thermal dissipation, gradually developing into a LA phonon cavity.[53, 58] [54]This cavity strongly reflects LA phonons, thereby suppressing Klemens-type energy relaxation and creating a phonon bottleneck.[59] The corresponding macroscopic manifestation is the extremely low thermal conductivity observed in MHPs.[60] (4) A necessary condition for LER formation is suppressed acoustic phonon transport that enables phonon confinement within a cavity. (5) Intrinsic subgap absorption and a relatively high defect density further support LER formation and subgap carrier upconversion.[61]

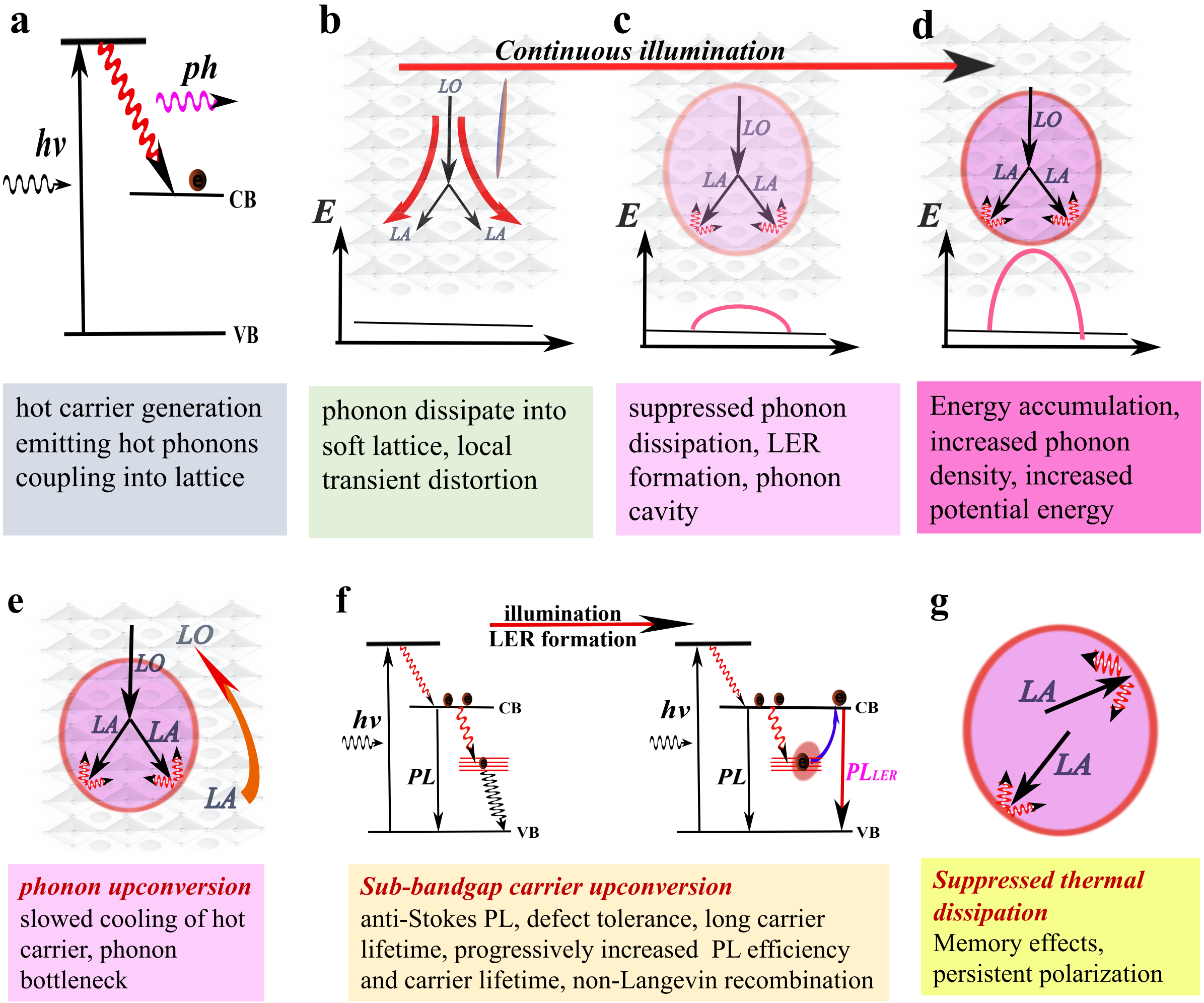

**Fig. 3**. (a-d) Dynamic formation of lattice energy reservoirs as a unifying framework [45-47], (e-g) LER-induced physical effects and experimental features – phonon upconversion, progressively increased PL efficiency, dynamic defect tolerance and memory effect due to suppressed dissipation within LERs.

**An LER should not be regarded simply as a polaronic lattice distortion.** A polaron describes the coupling of a carrier to a local lattice distortion, whereas an LER represents a subsequent nonequilibrium energy-storage state in which lattice energy becomes spatially localized and its dissipation is strongly suppressed. An LER requires progressive energy accumulation, spatial localization, suppressed phonon dissipation, and delayed feedback of the stored energy to electronic, ionic, or structural degrees of freedom, as summarized as four necessary characteristics for the formation and functional operation:

**(a)** **Strong electron–phonon–lattice interaction** enables phonon energy to be efficiently transferred to the lattice and stored as transient lattice distortion.

**(b)** **Progressive energy accumulation and spatial localization.** Under continuous excitation and sustained phonon injection, the lattice distortion can progressively develop into localized nanodomains containing a nonequilibrium mixture of LO/LA phonons and elastic potential energy associated with the lattice distortion.

**(c) Suppressed energy dissipation and phonon confinement.** The localized lattice nanodomain develops an energetic contrast with its surroundings and can act as a phonon cavity, suppressing acoustic-phonon-mediated energy dissipation.

**(d) Delayed feedback of the stored lattice energy.** Once sufficient energy is accumulated, the LER enables unusual LA-LO phonon upconversion and sub-bandgap carrier upconversion by which LER can transfer part of its stored lattice energy back to electronic or other degrees of freedom through phonon-mediated processes. This provides a common physical basis for various anomalous phenomena such as photobrightening or defect healing, anti-Stokes PL, dynamic defect tolerance, and non-Langevin recombination with variable long carrier lifetimes, as well as persistent lattice polarization and memory effects.

### 3.1 Acoustic-Optical Phonon Upconversion and slowed cooling of hot carriers

Upon hot carrier photogeneration, the thermalization generally includes three distinct relaxation stages: (1) hot carrier thermalization (Fröhlich interaction) via carrier-carrier scattering, the hot carriers reach a quasi-equilibrium Fermi-Dirac distribution on a timescale of 100 fs; (2) LO phonons decay to LA phonons via symmetric Klemens-decay and anti-symmetric Ridley-decay[49]; where one LO phonon decays into two LA phonons with energy and momentum conservation; (3) Acoustic phonons propagate and dissipate their energy into the surrounding lattice. Mismatch between LO and LA phonons can result in a phonon bottleneck, slowing the cooling of hot carriers by breaking energy and momentum conservation.[49, 62] However, studies have confirmed that MHPs do not exhibit this phonon mismatch. Instead, the phonon bottleneck in MHPs is ascribed to abnormal acoustic–optical (LA-LO) phonon upconversion.[20]

Phonon upconversion (LA to LO) occurs only under an extremely high density of LA phonons. The probability of phonon transition LO →2LA, $W_{LO \rightarrow 2LA}$, by Klemens relaxation (phonon down conversion) can be expressed as

$$W_{LO \rightarrow 2LA} \propto (n_{LA}(q_1) + 1)(n_{LA}(q_2) + 1) \qquad (1)$$

While the probability of upconversion 2LA → LO ($W_{2LA \rightarrow LO}$):

$$W_{2LA \rightarrow LO} \propto n_{LA}(q_1) \cdot n_{LA}(q_2) \qquad (2)$$

In conventional condition $W_{LO \rightarrow 2LA} \gg W_{2LA \rightarrow LO}$ therefore effective LO-LA is normally observed and phonon upconversion is extremely low probability.

Upon hot LER formation, LA phonon dissipation is suppressed by the strained LER boundary. LA phonons can accumulate within LERs with a high population $n_{LA} \gg 1$, which makes phonon upconversion feasible. The significantly slowed cooling process has been widely observed in MHPs under high-fluence excitation, which is ascribed to acoustic-to-optical phonon upconversion as phonon bottleneck,[10, 20, 21, 63 28] **Fig. 3e**. In conventional semiconductors with highly efficient thermal transport, such a high density of phonons is unfeasible. Therefore, the probability of LA - LO upconversion is extremely low, LA - LO phonon upconversion is rarely observed even under high fluence excitation.

## 3.2 Subgap Carrier Upconversion and LER governed carrier recombination

In semiconductors, Shockley - Read - Hall (SRH) recombination by defect trapping is a major energy loss channel. As soon as charge carriers are trapped at the defect sites as subgap states, their energy can efficiently relax through thermal dissipation. Within hot LERs, LA phonon dissipation is suppressed, which in turn impedes the relaxation of sub-bandgap electrons. Instead, the sub-bandgap carriers can be upconverted to the conduction band and the hot LERs provide the extra energy, **Fig. 3f.** In this way, the stored energy in LERs feeds back to the electronic system; therefore, the intrinsic electron dynamics, temporal evolution of the carrier population in electronic states, are altered.

The upconversion of sub-bandgap electrons via multiple phonon absorption is governed by Boltzmann statistics in combination with quantum perturbation theory. At room temperature, the available thermal energy is only ~26 meV, while the phonon energies in MHPs are typically less than 10 meV.[64, 65] Anti-Stokes fluorescence observed in MHPs, with energy gains up to several hundreds of meV, is highly unlikely within a uniform lattice without LERs. Each phonon mode has a thermal occupation probability given by the Bose-Einstein distribution: in the high-energy limit ($\hbar\omega \gg k_B T$), this reduces approximately to $n_{ph}(\omega) \propto e^{-\hbar\omega/k_B T}$. If multiple ($n \geq 2$) phonons are involved, the probability multiplies:

$$P \propto e^{-n\hbar\omega/k_B T} \tag{3}$$

The transition rate W for multiple phonon processes can be expressed as:

$$W \propto |M|^2 \cdot P \tag{4}$$

where M is the matrix element which becomes more complex and weaker for higher-order processes, and P is the phonon occupation probability, which exponentially decreases with the number of phonons. Therefore, multiphonon processes are exponentially less probable, as they require simultaneous occupation (or sequential absorption) of multiple phonons. In conventional semiconductors, the probability of achieving such multiphonon absorption for anti-Stokes fluorescence is extremely low. Within LERs, a high density of phonons accumulates, which makes multiphonon absorption feasible, leading to subgap electrons upconversion and efficient anti-Stokes fluorescence.[25, 39] One of the direct effects of LERs is efficient anti-Stokes fluorescence, which has been uniquely observed in halide perovskites[23, 38, 39], with an energy gain up to 220 meV.[66] Such efficient single-photon upconversion fluorescence was proposed to be ascribed to resonant multiphonon assistance,[23] consistently interpreted by the LER theory[25, 47], **Fig. 3f**. It should be noted that multiphonon absorption can occur efficiently in MHPs with relatively high defect density under low excitation intensity, which contradicts established semiconductor theory. An efficient upconversion is expected because of the unique subgap absorption[61] together with long LER lifetime in MHPs, which has been confirmed by the experiments of excitation-fluence-dependent fluorescence.[23, 38, 39]

LER-induced sub-bandgap carrier upconversion directly result in defect tolerance. For general defect-assisted recombination in semiconductors, electrons are trapped into defect sites and relax efficiently to the valance band. There exists strong defect trapping in MHPs due to relatively high defect density.[34, 67] However, the trapped subgap carriers cannot effectively dissipate their energy to the surrounding lattice due to suppression by the strained LER boundary. Instead, the subgap carriers can be upconverted back to the conduction band. Therefore, these defect trapping does not result in energy loss.

In conventional semiconductors, the intrinsic carrier lifetime is determined by the strength of electron-hole interaction that is expressed by wavefunction overlap, and defect trapping results in decreased carrier lifetime. In halide perovskites upon hot LER formation under continuous excitation, more subgap carriers are upconverted to the conduction band as an additional carrier population, which extends the population time. Consequently, the carrier lifetime is prolonged due to long-lasting carrier population in the conduction band.[47]

### 3.3 Ionization within LERs and mobile ion generation

Mobile ions are among the most intriguing features of MHPs, as they play an essential role in driving phase segregation and I-V hysteresis, as well as serving as a fundamental mechanism for instability.[68] Under light illumination, ionization may occur and generate additional interstitials and vacancies as mobile ions and defects. Under continuous phonon injection, higher phonon population, local lattice distortion with increased elastic potential energy progressively accumulated within LERs, which provides an additional nonequilibrium energetic driving force for generating additional mobile ions and defects. This can rationalize the generation of mobile ions even at relatively low-fluence illumination. In terms of mobile ions, two aspects are expected: (1) the ions of $MA^+/FA^+/Cs^+$, $Pb^{2+}$ and $I^-$ can be activated and escape from the restraint of the lattice, which increases the density of mobile ions and defects; (2) within the LERs, mobile ions can obtain a persistent energy supply as the driving force for mobile ion migration, which can further induce various phenomena relevant to instability.

### 3.4 Electron dynamics correlated to LER formation and Suppressed Dissipation

Within LERs, the energy cycle of storage and feedback is established between electrons and lattice through phonon coupling. The suppressed energy dissipation within LERs can give rise to a diverse array of ultraslow phenomena. Under continuous illumination, LERs gradually accumulate energy with progressive formation of hot LERs. This results in dynamic defect tolerance and gradually increased PL efficiency accompanied by prolonged carrier lifetime, because the rate of subgap carrier upconversion correlates with both the average potential energy of LERs relative to the surrounding lattice and the density of hot LERs. Illumination-induced PL enhancement, also termed photobrightening, as well as dynamic defect tolerance,[12, 36, 37, 67] can correlated with the progressive formation of hot LERs.

When terminating light illumination, the stored energy in LERs, in the form of elastic potential energy from lattice deformation, cannot quickly relax into the surrounding lattice but instead dissipates at a suppressed rate. Thermal energy dispersion to the surrounding lattice is the major channel for energy relaxation. Due to the suppression of thermal transport by strained LER boundary, the energy relaxation can be very slow, which results in various ultraslow phenomena, generally in timescales of seconds to hours. The ultraslow energy relaxation may be manifested in various forms, including lattice recovery and mobile ion, redistribution, as well as retained capability for driving subgap carrier upconversion. It exhibits various observations, such as persistent structural polarization[26], memristor or memory effects,[69] ferroelectric effects,[26, 70] and ultraslow variation of PL efficiency and carrier lifetime under continuous illumination as dynamic defect tolerance.[36, 71] LER-induced subgap carrier upconversion as efficient single photon upconversion (**Fig. 4b-c**), LA-LO phonon upconversion for slowed cooling of hot carrier (**Fig. 4d**), and progressively prolonged carrier lifetime under continuous excitation (**Fig. 4e**), have been widely reported in halide perovskites.[12, 15, 36, 37, 72], consistent with the prediction according to LER theory.

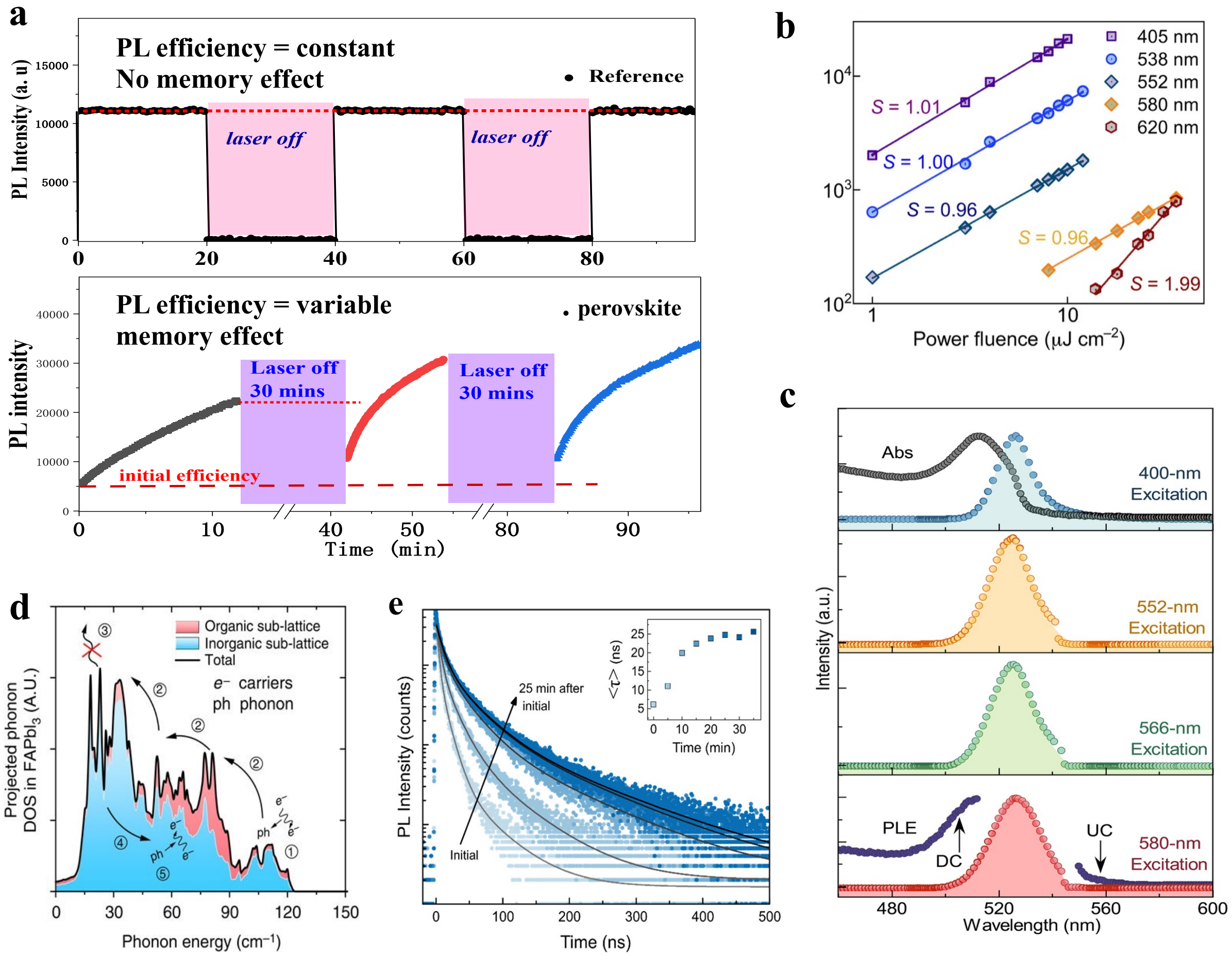

**Fig. 4.** Representative experimental observations consistent with the LER framework. (a) progressively increased PL efficiency and memory from in situ time-dependent PL experiments, in contrast to conventional semiconductors without LER effect; (b) Excitation power

dependence of the PL intensity for a PEPI micro platelet.[38] *Copyright 2023 AAAS. Reproduced with permission.* (c) Absorption, PLE, and excitation energy-dependent PL spectra of a PEPI micro platelet. a.u., arbitrary units.[38] *Copyright 2023 AAAS. Reproduced with permission.* (d) acoustic to optical phonon upconversion occurring in halide perovskites as phonon bottleneck,[20] *Copyright 2017 The Authors.* (e) progressively prolonged carrier lifetime under continuous excitation.[18] *Copyright 2023 ACS. Reproduced with permission.*

### 3.5. Connecting Cross-Timescale Anomalies Through a Common Nonequilibrium Picture

The LER framework connects phenomena that are usually treated separately by assigning them to different stages of the same energy-storage-feedback cycle. After photoexcitation, carriers inject energy into the soft lattice through phonon emission. If part of this energy is stored in LERs rather than rapidly dissipated, the lattice becomes an active nonequilibrium reservoir that can influence later electronic, ionic and structural responses.

In this picture, slowed hot-carrier cooling reflects the early-time consequence of suppressed phonon dissipation. Acoustic phonons accumulate within LERs enabling acoustic-optical phonon upconversion or carrier reheating. Anti-Stokes fluorescence and subgap carrier upconversion reflect the reverse process: stored lattice energy is fed back to trapped or subgap carriers, allowing them to repopulate emissive states. Dynamic defect tolerance and photobrightening arise when this feedback reduces the net loss from defect trapping and increases radiative carrier populations under continuous illumination.

Variable carrier lifetime can then be understood as a state-dependent measurement of the evolving carrier-lattice system. As LERs progressively form and accumulate energy, the balance between recombination loss and lattice-mediated carrier repopulation changes. The apparent lifetime therefore depends on illumination history, excitation density, repetition rate and detection dynamic range, rather than only on fixed recombination constants.

At longer timescales, slow LER relaxation provides a route to memory, persistent PL efficiency changes, ion redistribution and structural polarization. The microscopic pathways may differ between compositions and device structures, but the common feature is delayed release of stored lattice energy. **Fig. 4** illustrates representative signatures of this connection, including illumination-induced PL enhancement with memory (**Fig. 4a**), anti-Stokes fluorescence (**Fig. 4b-c**), acoustic-optical phonon upconversion (**Fig. 4d**), and progressively prolonged carrier lifetime (**Fig. 4e**). Thus, the same nonequilibrium principle links ultrafast cooling, subgap upconversion, dynamic recombination and slow memory: halide perovskites can store excitation energy in the lattice and return it across multiple degrees of freedom over widely separated timescales. Table 1 summarizes the different interpretations from the reported literature and the LER framework for the anomalies spanning from picoseconds to hours.

Table 1 | Experimental signatures that distinguish the LER framework from reported mechanisms

| **Phenomenon** | **Mechanisms proposed in the literatures** | **LER interpretation** | **Potential experimental distinction** |
| --- | --- | --- | --- |
| **Slowed hot-carrier cooling** | Hot-phonon bottleneck, phonon reabsorption, polaronic effects[20, 63, 73, 74] | LER enables **LA–LO phonon upconversion**, prolonging phonon-mediated energy relaxation | Correlation between cooling dynamics and illumination-dependent phonon/lattice relaxation |
| **Anti-Stokes PL** | Polaron-mediated upconversion; resonant multiphonon absorption[23, 24, 38, 39, 75] (*statistically disfavoured)* | Sub-bandgap carrier upconversion driven by LERs, where localized nonequilibrium phonons and elastic lattice energy provide a persistent energy reservoir | Correlate ASPL efficiency with illumination history, LER formation/relaxation, and independently measured lattice/phonon dynamics |
| **Photobrightening** | Trap filling, defect passivation, ionic redistribution, structural relaxation[36, 37, 72, 76] | LER enables sub-bandgap carrier upconversion, which repopulates carriers and changes PL efficiency and apparent carrier lifetime | Correlation between PL evolution and the slowly evolving lattice state |
| **Long and variable carrier lifetime** | Trap filling /detrapping, dynamic disorder, polaronic effects, photon recycling[33, 77-79] | Delayed carrier repopulation through LER-mediated energy transfer introduces a time-dependent carrier pathway | Dependence on illumination history and LER relaxation |
| **Dynamic defect tolerance** | Defect passivation, ionic redistribution, carrier screening[3, 17, 34, 80, 81] | LER induced sub-bandgap carrier upconversion results in trapped carrier recycle and the efficiency depends on LERs and density | Correlation between defect-related response and lattice-energy evolution |

| **Phenomenon** | **Mechanisms proposed in the literatures** | **LER interpretation** | **Potential experimental distinction** |
| --- | --- | --- | --- |
| **PL efficiency superlinearity** | Defects for steady constant $\beta = 1.5$ [77, 82] | LER result in dynamic superlinearity with history dependent<br>$1 > \beta > 2$ | Excitation history dependent PL superlinearity |
| **Memory effects** | Trapped charge, ionic migration, structural relaxation[32, 83, 84] | Long-lived LERs retain nonequilibrium lattice energy by the strained LER boundaries and provide delayed feedback | Optical/electronic recovery correlated with lattice/phonon relaxation |
| **Ion migration** | Vacancy migration, electric fields, chemical-potential gradients, lattice strain[41, 79, 85, 86] | LER provides an additional nonequilibrium lattice-energy contribution to the local driving landscape | Correlation between migration kinetics and the evolving lattice/phonon state |
| **Exciton dissociation** | Thermal activation, dielectric screening, defects, polaronic effects[87-89] | LER boundaries provide localized energetic/strain fields that can facilitate intrinsic exciton dissociation | Correlation between dissociation and formation/relaxation of LER boundaries |
| **Illumination-induced transparency (IIT)** | Not yet reported | LER-mediated sub-bandgap carrier redistribution/upconversion results in the persistent, illumination-history-dependent transparency | Simultaneous evolution of IIT and the LER-related lattice/phonon state |

## 4. Further Discussion

### Lattice energy reservoir: an analogue “phonon nano-battery”

The LER framework does not imply a breakdown of the established electron–phonon physics. The distinctive aspect of the LER framework is the treatment of the lattice as an active, spatially heterogeneous energy-storage subsystem rather than solely as a pathway for irreversible thermal dissipation**,** in which energy transferred from photoexcited carriers is progressively accumulated as a coupled population of nonequilibrium phonons and elastic lattice distortion, while local structural boundaries suppress energy dissipation.

To lowers the entry barrier for LER understanding, an analogue "phonon nano-battery" is used to allow researchers to visualize the energy loop before diving into the complex mathematics of localized phonon density-of-states and non-radiative upconversion rates:

**a)** **Charging via phonon injection:** LER is "charged" internally by capturing excess energy from hot carriers via intense electron-phonon coupling.

b) **Elastic potential energy as “voltage”:** the LER stores energy mechanically as elastic potential energy within local lattice distortions, where the potential energy difference as the "voltage" of the LERs. There is an effective dynamic energy exchange between phonons and lattice distortion within the LERs.

c) **The micro-recycling discharge:** when trapped subgap carriers enter the LER domain, the nano-battery "discharges" its stored elastic energy via multi-phonon absorption, kicking those carriers back into the conduction band.

It should be noted the Physical Nuances between LER and a traditional battery:

d) **No physical electrodes**: The LER form and dissipate dynamically based on light intensity, local strain, and local crystal softness.

e) **Entropic vs. enthalpic storage:** The LER is a highly non-equilibrium thermodynamic state where energy is locked up locally due to suppressed thermal transport (acoustic phonon cavity) at the domain boundaries. It is more akin to a thermal-elastic cavity than a localized chemical cell.

f) **Loss mechanisms**: The LER "discharges" not just into useful upconverted electrons, but also continuously leaks energy to the bulk crystal lattice through residual acoustic phonon propagation as heat dissipation.

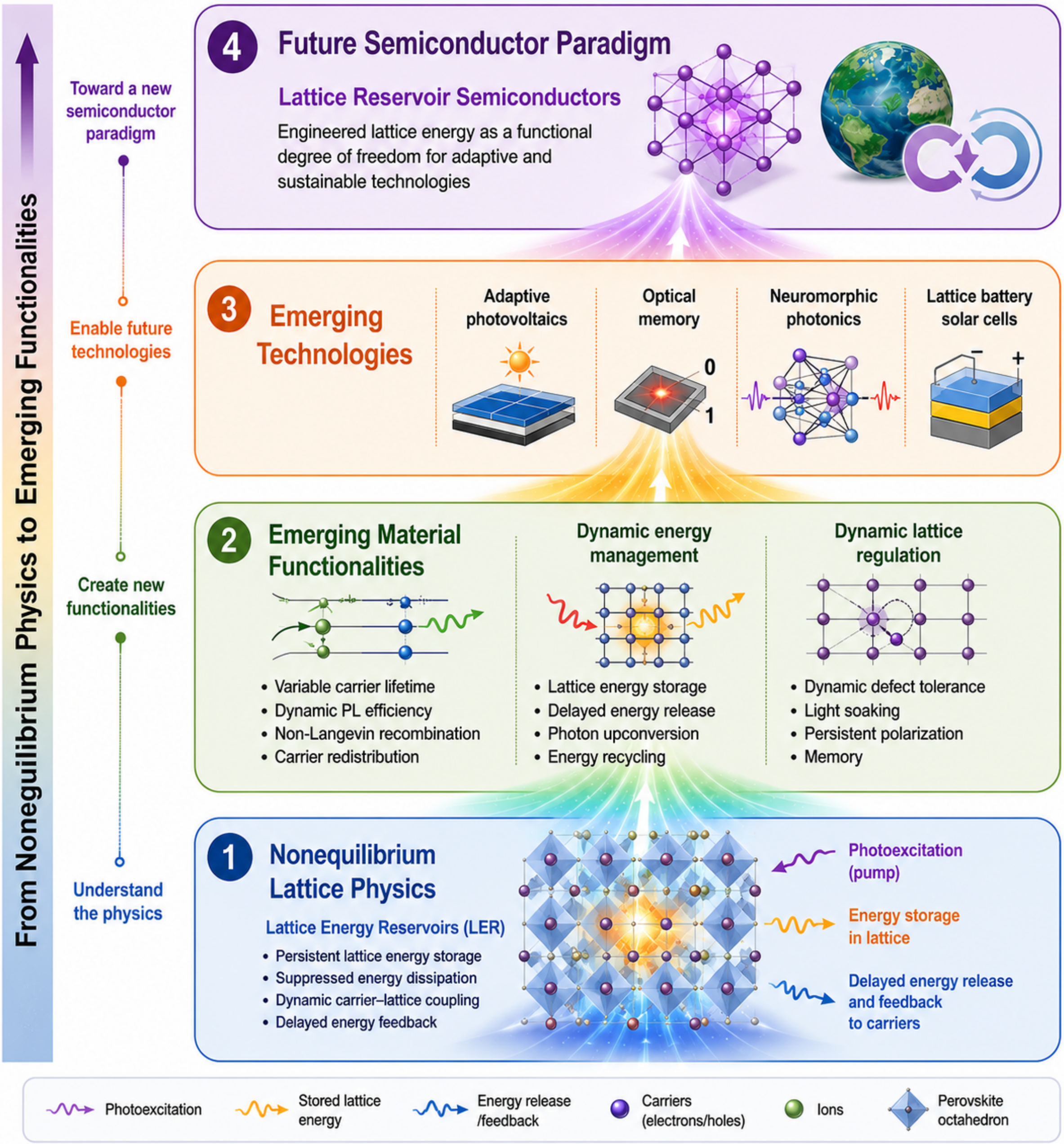

**Fig. 5** From nonequilibrium lattice physics to emerging material functionalities and future semiconductor paradigms. Schematic illustration of the conceptual progression proposed in this Perspective. At the foundation, lattice energy reservoirs provide a nonequilibrium lattice state characterized by persistent lattice energy storage, suppressed energy dissipation, and dynamic carrier–lattice coupling with delayed energy feedback. These unique physical characteristics give rise to emerging material functionalities, including dynamic carrier regulation, lattice-assisted energy management, and dynamic lattice regulation, which are difficult or impossible to achieve in conventional semiconductors. These functionalities may, in turn, enable new opportunities for adaptive optoelectronic devices, such as advanced energy-conversion systems, information-storage technologies, and intelligent photonic platforms. More broadly, the LER framework motivates the exploration of lattice reservoir semiconductors, in which engineered lattice energy becomes an active degree of freedom for controlling optoelectronic properties and creating functionalities beyond equilibrium semiconductor physics. Rather than representing a single device concept, this roadmap illustrates how nonequilibrium lattice physics can evolve into a new materials paradigm, where controlled lattice energy storage bridges fundamental physics, material functionalities, and future optoelectronic technologies.

## Are LERs unique to halide perovskites?

To the best of our knowledge, the LER concept, as formulated here to connect persistent lattice-energy storage with delayed electronic and ionic responses, has not previously been proposed for another semiconductor system. Importantly, however, the underlying physical principle may not be exclusive to halide perovskites. Materials possessing strong carrier–lattice coupling, soft and anharmonic lattices, localized structural distortions and suppressed energy dissipation may provide suitable conditions for the formation of analogous lattice-energy reservoirs. We therefore propose lattice-reservoir semiconductors (LRSs), **Figure 5,** as a broader class of materials in which nonequilibrium lattice energy can be spatially localized, retained and subsequently coupled back to electronic, ionic or structural degrees of freedom. Identifying such materials and experimentally establishing the corresponding reservoir states represents an important direction for future research.

## Experimental validation of LER framework.

The priority is to establish quantitative experimental tests of the LER framework and directly correlate carrier dynamics with lattice strain, phonon populations, ionic redistribution and structural evolution under well-controlled excitation conditions. Three questions are particularly important: where the energy is stored, how long it persists, and whether it can be transferred back to the electronic system. Time-resolved X-ray diffraction/GIWAXS and ultrafast electron diffraction can probe photoinduced structural evolution, but their spatial resolution is generally insufficient to directly resolve the predicted nanoscale LER domains. Raman, Brillouin, and THz measurements can probe phonon dynamics; However, the estimated nanometre-scale LER size and its continuously evolving nonequilibrium nature present significant challenges for direct spatial and temporal resolution. Consequently, measurements based on conventional time averaging or repeated excitation cycles may perturb or average out the state being probed. An important experimental strategy is therefore operando, time-dependent correlation of lattice/phonon signatures with electronic responses. In particular, demonstrating that the relaxation of a localized lattice state quantitatively correlates with delayed changes in carrier population, PL, carrier lifetime or sub-bandgap excitation would provide a stringent test of LER-mediated energy feedback. Modulating phonon dissipation, lattice stiffness or structural disorder should provide further routes to test the proposed reservoir mechanism. Furthermore, the intrinsic instability of halide perovskites may pose an additional serious challenge for these experiments. Equally important will be the development of theoretical models that explicitly incorporate dynamic lattice energy storage and delayed lattice–electronic feedback as internal state variables. Such efforts will not only determine the validity and generality of the LER framework but also deepen our understanding of nonequilibrium energy transport in soft semiconductors.

### Size, density and dimensionality of LERs.

The characteristic size of an LER is expected to be determined by the interplay between lattice distortion, phonon wavelength and boundary conditions. In the present framework, the LER size has been estimated from the experimentally observed THz response using the resonance condition of longitudinal acoustic phonons, providing a physically motivated nanometre-scale length. When the characteristic dimension of a distorted domain approaches an appropriate acoustic-phonon wavelength, its strained boundary can confine acoustic phonons and suppress energy dissipation, favouring further accumulation of lattice energy. Consequently, LER size is expected to influence the phonon spectrum, energy-storage capacity and relaxation lifetime. Under continuous illumination, progressive phonon-energy accumulation may also increase the density of LERs, in addition to increasing the stored energy within individual LERs. Such an evolution in LER density may be relevant to the gradual increase in PL efficiency observed under sustained illumination, because a higher density of LERs could increase the probability of carrier–LER interactions and thereby enhance LER-mediated carrier redistribution or energy feedback. The dimensionality of the host lattice should further affect the geometry, density and confinement of LERs. In layered perovskites, for example, anisotropic lattice dynamics and reduced dimensionality may modify phonon propagation and boundary confinement. Quantitative relationships between LER size, density, phonon wavelength, dimensionality and photophysical response remain important subjects for future investigation.

## 5. Conclusions and Outlook

Metal halide perovskites exhibit an exceptional range of nonequilibrium phenomena, including slowed hot-carrier cooling, anti-Stokes photoluminescence, dynamic defect tolerance, variable carrier lifetimes, photobrightening, and long-lived memory effects. Although these behaviors have traditionally been interpreted through separate physical mechanisms, they collectively suggest that the lattice plays a far more active role than that assumed in conventional semiconductor physics. The LER framework provides a unified perspective in which excitation energy can be transiently stored within the lattice, exchanged with electronic, ionic and structural degrees of freedom, and released through delayed feedback over multiple timescales. Within this picture, halide perovskites are viewed as intrinsically nonequilibrium materials whose optoelectronic properties evolve continuously with their lattice energy state and excitation history.

Beyond its implications for fundamental physics, the LER framework suggests that persistent lattice energy may become a new degree of freedom for engineering material functionality. Rather than serving solely as a passive structural scaffold or thermal bath, the lattice may actively regulate carrier dynamics, energy flow and structural evolution, giving rise to adaptive optoelectronic responses that are inaccessible in conventional semiconductors. If these nonequilibrium lattice states can be deliberately controlled, they may inspire new strategies for dynamic energy management, information processing and high-performance optoelectronic devices. More broadly, this perspective motivates the exploration of lattice reservoir semiconductors as a broader class of materials in which engineered lattice energy storage and feedback enable emerging functionalities beyond equilibrium semiconductor physics.

**Acknowledgement**

Authors acknowledges the financial support from Australian Research Council through Future Fellowship (FT210100806), the Discovery Project (DP220100603) and Linkage (LP240100504).

## Notes

The authors declare no competing financial interest.